\documentclass{egpubl}
\usepackage{eurovis2026}

\SpecialIssueSubmission    

\CGFccby

\usepackage[T1]{fontenc}
\usepackage{dfadobe}  

\usepackage{cite}
\BibtexOrBiblatex

\electronicVersion
\PrintedOrElectronic
\ifpdf \usepackage[pdftex]{graphicx} \pdfcompresslevel=9
\else \usepackage[dvips]{graphicx} \fi

\usepackage{egweblnk}
\usepackage{xspace}
\usepackage{relsize}
\def\code#1{{{\relsize{-1}\texttt{#1}}}\xspace}
\usepackage{amssymb}
\usepackage{relsize}
\usepackage{booktabs}
\usepackage{tabu}
\usepackage{multirow}
\usepackage[capitalise]{cleveref}
\usepackage{tikz}
\usepackage{listings}
\usepackage{stackengine}
\usepackage{algorithm}
\usepackage{algpseudocode}
\usepackage{makecell}
\usepackage{url}
\usepackage{breakurl}

\definecolor{ForestGreen}{HTML}{009B55}

\usepackage{listings}
\newif\ifsubmission

\title{Automatic Partitioning and Multi-GPU Rendering with ANARI}
\title{Automatic Data Parallel Multi-GPU Rendering in ANARI}
\title[Automatic-Transparent Data Parallel Multi-GPU Rendering in ANARI]{Automatic-Transparent Data Parallel Multi-GPU\\Rendering in ANARI}
\title{Automatic Data Parallel Rendering using ANARI Auto-Splitting}
\ifsubmission
\author[Submission ID 1239]{Submission ID: 1239}
\else
\author[S.~Zellmann et al.]
{\parbox{\textwidth}{\vspace{-4em}\centering Stefan~Zellmann$^{1}$\orcid{0000-0003-2880-9090},
    Serkan~Demirci$^{2}$\orcid{0000-0001-8805-5310},
    Milan Jaroš$^{3}$\orcid{0000-0003-4630-5339},
    Andrea Paris$^{4}$\orcid{0009-0004-5498-1489},
    Jefferson Amstutz$^{4}$\orcid{0000-0001-6002-3739},\\
    Alper~Sahistan$^{5}$\orcid{0000-0002-3480-7713},
    U\u{g}ur~G\"{u}d\"{u}kbay$^{2}$\orcid{0000-0003-2462-6959},
    Valerio Pascucci$^{5}$\orcid{0000-0002-8877-2042},
    and Ingo~Wald$^{4}$\orcid{0000-0003-0046-713X} 
        }
        \\
{\parbox{\textwidth}{\vspace{-2em}\centering $^1$University of Cologne~$^2$Bilkent University~$^3$IT4Innovations, VSB - Technical University of Ostrava~$^4$NVIDIA~$^5$University of Utah
       }
}
}
\fi

\definecolor{darkgreen}{rgb}{0,0.5,0}
\definecolor{midgreen}{rgb}{0,0.6,0}
\definecolor{lightgreen}{rgb}{0,0.8,0}
\definecolor{darkred}{rgb}{0.6,0,0}

\newif\ifdiff

\ifdiff
\usepackage{soul}

\def\removed#1{\textrm{\color{red}\st{#1}}}
\else

\def\removed#1{}
\fi

\teaser{
  \vspace{-3em}
 \includegraphics[width=\linewidth]{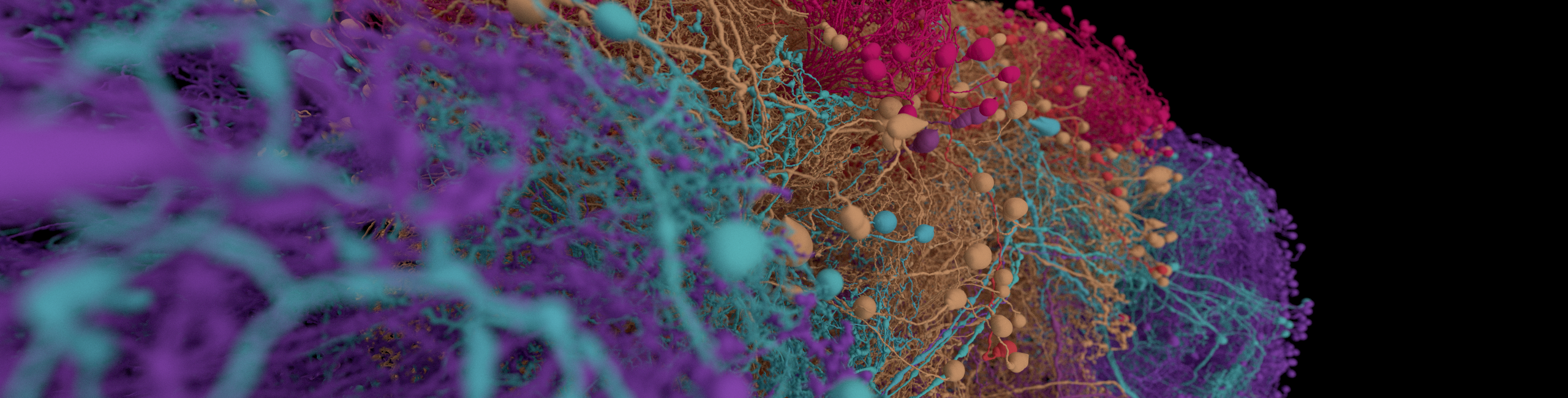}
 \centering
 \vspace{-2em}
 \caption{\label{fig:teaser}%
 Multi-GPU visualization of the drosophila whole-brain connectome data
 set~\cite{droso} on four NVIDIA~H100 GPUs using our automatically data
 parallel ANARI back-end.  The data set consists of 730~M curve primitives with
 variable-size radii and vertex colors. Our automatic partitioner splits the
 data and path traces it interactively without the user even needing to know
 the data is distributed.  Using ANARI, this framework is available in
 off-the-shelf sci-vis applications like ParaView.
 }
}

\begin{document}

\maketitle
\begin{abstract}
One of the dominant challenges in sci-vis rendering is the size of data, in
particular so when rendering is supposed to be done on GPUs. The typical
approach to bypass the memory limit of a single GPU is to perform data-parallel
rendering---typically via MPI---but doing this comes with non-trivial
requirements for both the apps and their users. In this paper, we propose
an approach that---by exploiting several useful properties of the ANARI
API---allows an ANARI back-end to perform \emph{transparent} data parallel
multi-GPU rendering where all data partitioning and data-parallel rendering
happen on the back end, but in a fully-automatic way; i.e., without the app
having to do anything to
make this happen. This allows an app the get all the benefits of GPU
rendering while still being able to pretend it was just talking to a single--but much larger---GPU.
\end{abstract}

\section{Introduction}
\label{sec:intro}
Many computationally demanding workflows these days run on multi-GPU systems.
Scientific simulations run on multi-GPU clusters, CAD applications on graphics
workstations, and visual effects often uses cloud instances that are equipped
with multiple GPUs. What these applications have in common is that the data
output can be huge, and that the result is usually visualized using 3D
rendering. As the app runs on a multi-GPU system, consequently, so does the
visualization, and when the data exceeds the memory of a single GPU, it must be
distributed to the remaining GPUs and data parallel rendering must be used.



Quite commonly, the GPUs that come to use do not have full graphics stacks and
rendering capabilities anymore. Data center GPUs like NVIDIA's~H100 are
optimized for general-purpose computing or artificial intelligence workloads
and rasterization rendering, if supported at all, is emulated in software.
Therefore, rendering on such systems has converged to using some flavor of ray
tracing, due to the readily available and highly optimized ray traversal
kernels found in libraries like NVIDIA OptiX~\cite{optix}. High-level APIs sit
on top of those low-level kernel libraries and give access to real-time path
tracers to render the data provided by the app with the highest quality
possible. Examples of such high-level libraries and APIs are Intel's
OSPRay~\cite{ospray} and NVIDIA's Barney~\cite{barney}.

To avoid further divergence of those high-level libraries that fundamentally
implement the same kind of tasks---scene data management and render graph
traversal, volumetric and (iso-)surface as well as rendering of other geometric
primitives, image generation and display to offscreen targets or output to a
display---yet behind different APIs, Khronos has introduced the ANARI
standard~\cite{anari} to provide a common API for those libraries.

ANARI does not define a data parallel rendering API. That does not mean that
the user cannot do so by themselves, but any data parallel scene setup,
rendering, and synchronization must happen on the application side and are not
supported by the ANARI back-end. This is problematic because the user, even if
targeting a single compute node (with the combined memory of all of its GPUs)
but not the whole cluster, has to implement this using MPI or a similar
framework. Particularly, they have to start different processes themselves that
are each assigned their own GPU; the user has to partition and distribute the data to
those processes, and eventually has to render the data in parallel, while
making sure the processes get properly synchronized. Even when a multi-GPU /
multi-node ANARI back-end like Barney is used, expert knowledge about data
parallel rendering and data parallel computing in general is required that the
average user of a typical off-the-shelf sci-vis app usually does not have.

Prior adaptations of ANARI for data parallel rendering~\cite{dpanari} made the
assumption that the data is pre-partitioned. This might be true if the data comes
from a simulation, but cannot generally be assumed to be the case, so that more
expert knowledge is necessary about spatial or object partitioning with
kd-trees, macrocell grids, etc. That places another heavy burden on the user's
or app developer's shoulders.

In this paper we explore how to realize \emph{automatic-transparent} multi-GPU
rendering with ANARI. The user has access to the GPU memory of the whole
compute node. From the user's perspective, the system is monolithic, and the fact
that memory is distributed across GPUs is hidden from them. Consequently, the data
is distributed automatically and transparently among the GPUs. Even though the
data is distributed, our framework provides high-quality path tracing with
shadows, ray-traced ambient occlusion, area light sources, surface reflections,
and volumetric scattering. All that happens transparently to the user who
interacts with the application as though it was running on a single-GPU system.

\section{Background and Related Work}
In this work we explore data parallel rendering behind a production API and
review related work on rendering APIs in general; we then look at data parallel
and multi-GPU rendering in particular. We provide a more detailed discussion on
data-parallel rendering with ANARI.

\subsection{Rendering APIs}
Sci-vis apps usually have renderers with an internal graph representation.
Examples are VTK~\cite{vtkBook} and ParaView~\cite{paraview} that internally
use a scene graph structure for object lifetime management. Even those
frameworks have a modular architecture where different renderers can be chosen
at run-time; e.g., instead of using the core OpenGL renderer in VTK, one can
optionally use OSPRay~\cite{ospray} or VisRTX~\cite{visrtx}. This modular
design logically subdivides the app into a back-end part responsible for image
generation, and a front-end part responsible for user interaction.

The interesting question arises: which part---either front-end or back-end---is
responsible for object lifetime management. In the case of VTK, there is a
complex scene graph managed by VTK itself, and (when enabling either of those
back-ends) a more lightweight \emph{render graph} that is managed by OSPRay or
VisRTX. The render graph reflects the current state of the back-end;
manipulation of that state goes through the VTK scene graph which is then
translated to the render graph as required. While the scene graph provides a
user-centric API, the render graph reflects the implementation details of the
rendering back-end.

When the app is subdivided in this way, the back-end still requires an API for
the user to manipulate the render graph, virtual camera and image/film
abstractions, and to render images and obtain the result. In the case of OSPRay
this is a C99 API that allows for setting up typical data such as meshes,
volumes, instances, lights, physical materials, or different camera
abstractions.

\subsection{Data Parallel and Multi-GPU Rendering}
Different data parallel renderers and rendering APIs have been proposed in the
past. Often the sort-last method is used~\cite{molnar1994sortingclass} where
the data is a priori distributed to the parallel resources (processes, GPUs,
etc.), intermediate images are rendered in parallel, and these images at the
end are combined using \emph{compositing}. Rendering systems use this method for
both surface data~\cite{equalizer} and for
volumes~\cite{Moreland:SortLast,Peterka:2009b}. ParaView~\cite{paraview} also
supports sort-last data parallel rendering. Intermediate images are generated
simultaneously by multiple instances of ParaView's render server app
\code{pvserver}. Compositing is implemented with IceT~\cite{icet}.

Sort-last compositing is not compatible with ray tracing if global illumination
effects such as reflection or shadows are desired. In those cases, shadow- and
other secondary rays will search for occluders or reflections and the
respective data may not be present on the process, or GPU, the ray is traced on.
In that case, the data is distributed similarly to sort-last, but rays must be
distributed across nodes during rendering, which then becomes a complex
scheduling problem~\cite{Navratil12}. Different rendering systems have been
proposed, e.g., by Abram et al.~\cite{galaxy} using MPI, by Jaros et
al.~\cite{Jaros:2021} for multi-GPU rendering, or by Zellmann et
al.~\cite{zellmann} and by Wald and Parker~\cite{brix} presenting different
solutions for data-parallel rendering of massively instanced 3D datasets.
Hybrid image and data parallel rendering was proposed by Zellmann et
al.~\cite{islands}, their work also shows that, especially with data parallel
path tracers, (na\"ively) adding more compute resources to the same problem
size results not only in diminishing but in negative returns. Given a fixed
number of pixels rendered and a fixed amount of data, it is desirable to use as
few processes or GPUs as possible.

Intel's sci-vis renderer OSPRay~\cite{ospray} also has a data-parallel ray
tracing renderer that uses a distributed framebuffer
abstraction~\cite{usher_scalable_2019}. This renderer only supports ray casting
and no shadows or global illumination, though.

A method to efficiently realize data-parallel path tracing on multi-GPU systems
connected via NVIDIA's NVLink or NVSwitch technology was recently proposed by
Wald et al.~\cite{rqs}. Most of the ray or path tracing systems reviewed so far
minimize the overall ray workload to reduce the overall bandwidth requirement.
This is accomplished by building complex acceleration structures, either over
space~\cite{zellmann} or over objects~\cite{brix}. With NVIDIA's fast multi-GPU
interconnect technology, higher bandwidth is available, and Wald et al.\
use that to design a simpler system that generates rays for each pixel,
traces them locally, and then passes ray buffers for the whole image around in
a ring communication pattern. Eventually, every GPU will have traced every ray,
and the result, now finally back on the GPU the ray was spawned on, contains the
global closest intersection and other hit information. With this approach, the
quality of the global acceleration structure is less important, as all rays
will be sent over the interconnect anyway, so that simpler and potentially
faster data partitioning schemes can be used. Our framework also uses this
\emph{ray queue cycling} approach by Wald et al.

\subsection{Data Parallel ANARI}
ANARI~\cite{anari} is an emerging standard drawing inspiration primarily
from Intel's OSPRay~\cite{ospray}. It adopts a render graph
structure similar to that of OSPRay and provides C99 and C++ APIs with
reference counting object lifetime management. ANARI does not explicitly expose
data parallelism, but when following a number of conventions, it can be used in this
way, as was proposed by Wald et al.~\cite{dpanari}. For that, the developer of
the data parallel app has to adhere to a bespoke set of rules.

The assumption behind the \emph{data parallel} ANARI (DP-ANARI) paradigm by
Wald et al.\ is that the app is data parallel itself, which is usually realized
with MPI. In the case of ParaView, e.g., one would run multiple instances of
the \code{pvserver} rendering server app in parallel on an MPI communicator.
Custom apps would implement interprocess communication directly using MPI.

Similar to how general MPI applications have a set ordinary C/C++ functions
that are called independently by each process, a number of blocking functions,
and some functions that are called collaboratively by all processes on the MPI
communicator. DP-ANARI has a similar set of rules how to collaboratively
generate an image of a 3D scene partitioned among multiple ranks. Adhering to
those rules, data-parallel rendering can be realized on top of ANARI without
introducing additional API calls as extensions.

Objects in the DP-ANARI paradigm are identified as \emph{globally consistent}
in that every rank must have one of them. Examples are frame or world objects.
Other objects that are global are required to additionally have the same
parameter values on each rank for the program to be well-behaved; examples are
camera objects or light sources (in the case the lights are not distributed
themselves). \emph{Data objects} such as meshes, geometries, or spatial fields
are considered \emph{locally defined} but \emph{globally visible}, i.e.,
objects are distributed across ranks, but affect secondary visibility
(reflection, shadows) globally. Frame objects are special in that they can be
mapped and consumed only on the main rank (e.g., rank~0) of the MPI
communicator.

With all ANARI objects falling in either of those categories, ANARI API calls
are either independent on each rank---which is the case for the majority of
calls---while others are \emph{collaborative} in that all ranks must
participate in them. The most obvious example of a collaborative ANARI API call
is \code{anariRenderFrame}. Other examples are \code{anariGetProperty} on
global objects such as world or frame objects, or \code{anariRelease} on the
ANARI device itself. Collaborative ANARI calls behave as rank-synchronizing
operations.

DP-ANARI does not explicitly specify how images are created, but assumes the
use of an ANARI device that is data parallel; Wald et al.~\cite{dpanari}
provide sample implementations, one that realizes a data-parallel path tracer
(``Barney''~\cite{barney}) using ray queue cycling; and another that uses
sort-last compositing and that dispatches and synchronizes the rendering
workload to any other (non-data parallel) ANARI device. The DP-ANARI paradigm
is very powerful in that it imposes no extensions on top of ANARI whatsoever,
but at the constraint that the app developer has (and is required to exert)
non-trivial control over parallel rendering and app synchronization with MPI.
In the following, we propose how to hide all that complexity from the app
developer and user if such fine-grained control is neither necessary nor
desired.

\section{Method Outline}
We present how to automatically partition and then render ANARI's render graph
on multiple GPUs in parallel. We realize this by implementing our own ANARI
back-end (following ANARI's terminology called a \emph{device}). This device
serves as an intermediary layer between the application and the data parallel
ANARI implementation \emph{Barney}~\cite{barney}. Barney provides multi-GPU
data-parallel rendering using a mechanism called \emph{device tethering}.
To the application, our back-end presents itself as an ordinary ANARI device:
no data parallel conventions~\cite{dpanari} are used, nor does the device have
any extensions related to data parallelism. The user just issues ordinary
single-process ANARI calls as they would with a non-data-parallel
ANARI back-end.

An important implementation detail of Barney is that rendering uses ray queue
cycling~\cite{rqs}, i.e., every processor will see every ray at some point in
time and exactly how the data is partitioned does not affect correctness, nor
is a specific partitioning type critical for performance. That allows us to
prioritize simple (and by that fast) partitioning and splitting algorithms that
make efficient use of the available GPU memory, and place less emphasize on how
the data is well-distributed in space. Partitioning and parallel rendering
consists of the following steps:

\begin{enumerate}
  \item
\textbf{Pre-splitting:} the data gets split into chunks so that none of them
exceeds the maximum available GPU memory size.

  \item
\textbf{GPU assignment:} chunks are assigned GPU IDs using bin-packing.

  \item
\textbf{``Tally'' render graph construction:} the data objects assigned to the
GPUs are collected using a special graph data structure that can be traversed
by back-ends, e.g., to initialize a renderer.

  \item
\textbf{Data parallel rendering:} given the GPU assignment and graph data
structure, the data is visualized with the data parallel renderer Barney based
on ray queue cycling.
\end{enumerate}
We detail these steps in the following sections.

\section{Scene Creation and Data Partitioning} \label{sec:builder}
We first describe how the data is partitioned and assigned to the GPUs,
and discuss rendering the data in \cref{sec:rendering}.

\subsection{ANARI Render Graph Setup}
\begin{figure}[ht]
\begin{center}
  \includegraphics[width=.96\columnwidth]{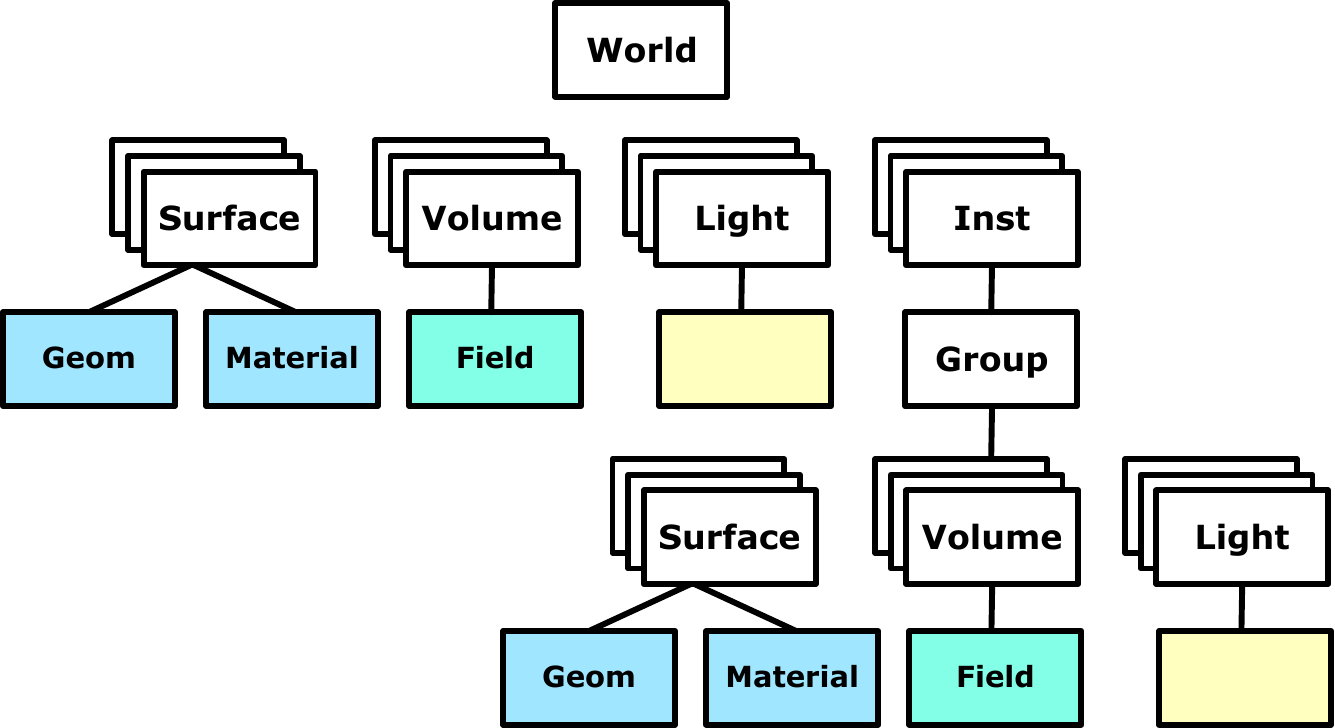}
\end{center}
\vspace{-1em}
\caption{\label{fig:anari-recap}%
  The ANARI render graph. Group nodes manage lists of surfaces, volumes, and
  lights. Surfaces pair geometries with materials; volumes pair spatial fields
  with transfer functions. World nodes are special group nodes that have an
  extra list of instances, allowing the render graph to become at most two
  levels deep.
}
\vspace{-1em}
\end{figure}
Before discussing data partitioning, we first summarize how scene data is
organized with ANARI in general. The structure of the data from the perspective
of the front-end app is explained in detail in~\cite{anari}. We only briefly
recapitulate relevant aspects in \cref{fig:anari-recap}. The data is managed by
a render graph whose root object is called \code{ANARIWorld}. Children of the
world object are lists of \code{ANARISurface}s, \code{ANARIVolume}s,
\code{ANARILight}s, and \code{ANARIInstance}s. Surfaces represent geometry and
material tuples; volumes pair up spatial fields with transfer functions.
Instances host \code{ANARIGroup} objects, which are similar to worlds but do
not have an instance list. That allows an ANARI scene to have two levels of
instancing at most. Data objects such as geometry or fields can be referenced
by multiple surfaces or volumes, making this an acyclic graph and not
necessarily a tree.

ANARI objects are reference-counted internally; to
accomplish this the user is supposed to \code{anariRelease} objects that will
no longer be modified by the app. While the app still holds a valid reference
that was not released yet, the user can modify its state by setting parameters
and making the changes permanent by calling the function
\code{\mbox{anariCommit}}.

While the front-end side was described in detail in the
literature~\cite{anari,dpanari}, how to exactly implement back-ends was
mostly left as an implementation detail. The back-end developer is mostly free
in implementing the ANARI specification, yet the SDK provides a C++ API called
\emph{Helium} aiding the developer in that.  Our multi-GPU device builds upon
Helium. Helium lifts the burden of reference counting from the back-end
developer; the back-end classes for surfaces, volumes, group nodes, etc.
inherit from Helium base classes whose lifetime is managed automatically.

Helium does not directly execute \code{anariCommit} calls but initially stashes
them to a \emph{commit queue}. The commit queue is only processed as needed,
e.g., when the ANARI world is rendered, or properties like scene bounds are
queried. Once the commit queue gets processed, the dependencies for the commit
calls get satisfied by also (deferred) executing the commit calls of its
children. This causes an inherent traversal of the render graph. The typical
point in time the whole commit queue gets executed is on
\code{anariRenderFrame}. We tap into this approach by also executing the
partitioning step on frame rendering right after the commit queue is processed.
This allows us to keep a tally of which objects were added or have changed in
the graph, and their impact on GPU memory.

\subsection{Pre-Splitting} \label{sec:presplit}
\begin{figure}[ht]
\begin{center}
  \includegraphics[width=.98\columnwidth]{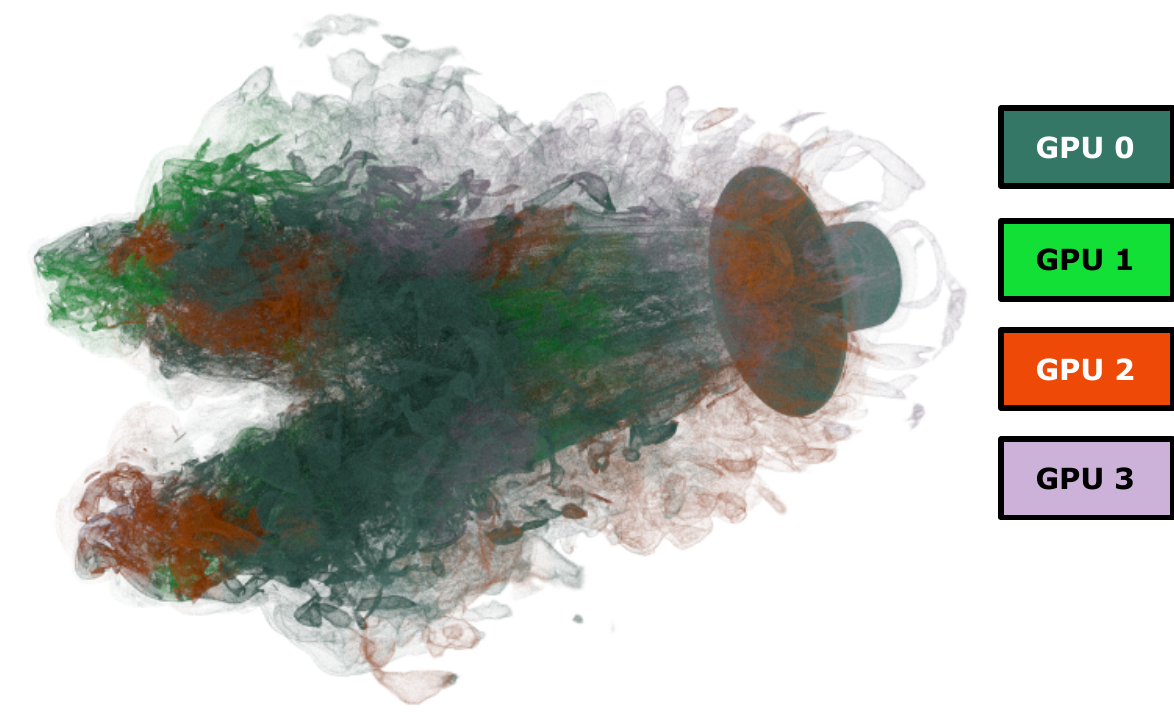}
\end{center}
\vspace{-1em}
\caption{\label{fig:lander-on-four-gpus}%
  Structured volume data set distributed across four GPUs. Since we use ray
  queue cycling, we do not have to account for the spatial arrangement of the
  splits but can instead employ a memory-efficient splitting and bin-packing
  heuristic.
}
\vspace{-1em}
\end{figure}
Once the object hierarchy was created and the commit queue was processed, we
traverse the render graph in a deferred way to perform the following steps on
the data. The first step involves pre-splitting large objects on the hierarchy
that would not fit into the memory of any single GPU.

As we use ray queue cycling~\cite{rqs}, the quality of the split partitions in
terms of their spatial arrangement, overlap, etc.\ is of minor importance (cf.
\cref{fig:lander-on-four-gpus}). One trait of the splits that is relevant, though
is their size in memory. Say the render graph hosts a single large object only
that as a whole saturates the memory of all available GPUs; in that ideal case
we prefer equal-size splits that are round-robin assigned to the GPUs. In
general we cannot assume such ideal workloads, though; if the render graph is
more heterogeneous and contains, say, one large object and a couple of smaller
objects distributed across different branches of the graph, more but smaller
splits will give us more options for how to distribute the data to the $N$
GPUs.

In any case, before distributing the data, we must keep tally of the individual
objects and their costs, and therefore first traverse the render graph to split
very large objects into a pre-defined or heuristically determined number of
subobjects. Objects of interest to us, during this phase, are geometry and
spatial field objects; we note that these are siblings of surface and volume
nodes, respectively, which themselves are children of other group or instance
nodes.

\subsubsection{Split Heuristics}
We consider different heuristics for splitting geometries and volumes. We
generally prefer heuristics that favor execution speed over quality.
The input to our splitter implementation is primitive bounding boxes and
primitive IDs. The splitter repartitions these and outputs a list of reordered
IDs, and \emph{clusters} (bounding boxes surrounding the primitives in the
cluster, and ID ranges into the reordered ID list). That
allows us to implement heuristics such as ``split-middle'' (objects are split
until they fit into memory, along the axis of the longest side, and at the
exact middle position) or ``equal-size'' (objects are distributed round-robin
into $N$ smaller objects so each GPU later holds the same number of
primitives).

These heuristics can be used interchangeably on meshes and other geometry
objects, or on unstructured or block-structured AMR volumes. Unstructured mesh
and block-structured AMR volumes will become ANARI core extensions in an
upcoming version of the specification; Barney implements the specification
proposal for these volume types, and so does our ANARI device.

Primitive bounding boxes are straightforward to compute for these data types.
In the case of block-structured AMR, blocks containing subgrids are considered
to be primitives. Structured volumes are subdivided into bricks of size $16
\times 16 \times 16$ so that each brick becomes a primitive---to avoid that
every voxel becomes a primitive, which would result in excessive memory use.
Structured volumes also require special handling in that the resulting
partitioning---a collection of multiple bricks---also needs to be comprised of
boxes. We therefore only use the split-middle spatial partitioning heuristic
for this kind of data.

\subsection{GPU-Assignment with Bin-Packing}
Now that we have split the geometry and spatial field objects into pieces that are
small enough to fit on a single GPU, we perform bin-packing where each bin
corresponds to one GPU. We traverse only the render graph's leaf nodes
(representing geometry or spatial fields) and enter them into a priority queue
that sorts them based on their memory cost. We determine those costs
heuristically, e.g., a triangle geometry will provide a conservative estimate
for the size of the geometry, taking the triangle count, overhead for BVH
nodes, etc., into account. We then use the priority queue to sort the objects
into the GPU bins, starting with the most costly objects in the queue. We aim
at using as few GPUs as possible and filling them up with as many objects as
we can, because the return of unnecessarily adding processors in data parallel
rendering usually diminishes or is negative~\cite{islands}.

It is now evident why the size of the pre-split object chunks influences the
GPU assignment---the smaller the objects, the easier it is for the bin-packer
to use the available GPU memory as efficiently as possible. The smaller the
objects are, the more tightly they can be packed; at the same time, smaller
objects can result in overhead that we found to generally be low but becomes
problematic when splitting into excessively many chunks.

When splitting objects, we also have to compact them. An obvious example is
triangle meshes given as a list of vertices and vertex attributes, and another
list of indices, but also a requirement for other data objects such as curve
geometry or unstructured or AMR volumes. When exercised on a mesh, the splitter
produces a new list of indices for each chunk it generates, and the
corresponding vertex lists need to be built up to get rid of such vertices that
are not shared by triangles in this cluster. This process
needs to be implemented carefully and with main memory restrictions in mind:
typical hardware configurations have on the order of 400~GB of GPU memory, vs.\
1.5~TB host memory, and do not permit the use of swap files. We particularly
avoid \code{std::map}-like data structures that use excessive amounts of
memory.

\subsection{``Tally'' Render Graph}
\begin{figure*}[ht]
\begin{center}
  \includegraphics[width=.96\textwidth]{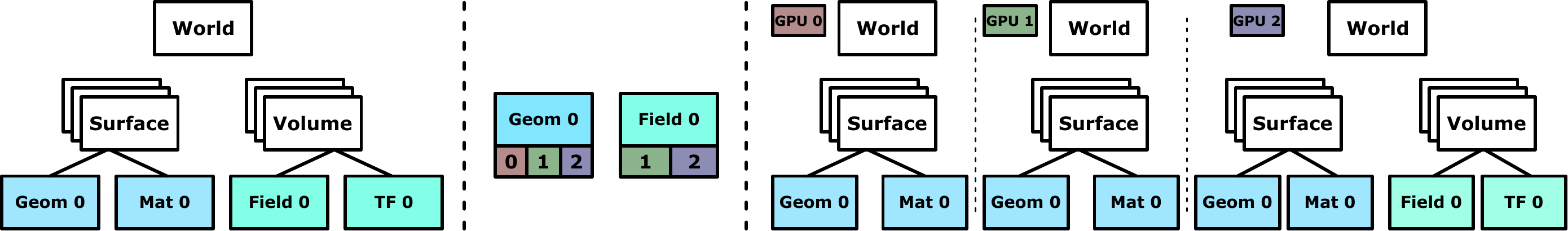}
\end{center}
\vspace{-1em}
\caption{\label{fig:tally-graph}%
  ANARI and tally render graphs. Left: the ANARI render graph from the app's
  perspective. The graph represents a scene with a geometry and a spatial field
  object. Middle: exemplary assignment of the data objects to three GPUs. The
  geometry gets assigned to GPU~0, 1, and 2; the spatial field gets assigned to
  GPU~1 and 2. Right: the tally render graph from the perspective of the GPUs.
  This representation allows us to traverse and collect all the objects on one GPU
  and convert them to a format that is amenable to rendering. In
  the tally graph, ancestors (surface, volume) and siblings (material, transfer
  function) of the data objects are replicated on each GPU as needed.
}
\vspace{-2em}
\end{figure*}
After the bin-packing stage, we have an assignment of all what we consider
\emph{data} objects to $N$ GPUs as a flat list but have yet to process the rest
of the render graph. To keep track of that assignment, we construct what we
call the \emph{tally render graph} that can later be converted back to a
renderable representation. The reason for this is to decouple the ANARI render
graph from the GPU-assigned render graph. The GPU-assigned render graph is
associated with a different view on the data objects depending on the GPU.

From the perspective of a single GPU, whether a slice of the tally graph is
active is determined by the data objects assigned to that GPU, as well as all
its parents or siblings; e.g., if a chunk of a geometry belongs on GPU~0, so
does the surface that geometry is on (its direct parent), but also the material
underneath that surface (the geometry's sibling). Similarly, the group and
world nodes also belong on GPU~0. If, say, that same geometry also has a chunk
on GPU~1, all the ancestors and siblings also belong on GPU~1. See
\cref{fig:tally-graph} for an example.

\section{Data-Parallel Rendering}
It is straightforward to convert the tally graph to a multi-GPU ANARI render graph.
We traverse the tally graph for each GPU, visit the objects visible on
that GPU, and construct the render graph by issuing the proper ANARI function calls.
When we encounter group nodes, surfaces, or transfer functions, we
automatically duplicate them on all the GPUs that also hold the respective data
objects because they are on the tally render graph. After we traverse the
graph for all GPUs, all objects are assigned to their slots.

\subsection{ANARI Device Tethering}
For multi-GPU rendering we use Barney~\cite{barney}, which at the time of
writing is the only data-parallel multi-GPU / multi-node device. In multi-GPU
mode the user creates multiple devices---one per each GPU. One of the devices
holds the final frame buffer, and the other devices are \emph{tethered} to it;
given a bespoke API, the devices negotiate which data to communicate among each
other. We transparently hide multi-device creation and tethering behind our own
device, which to the user appears as though it was running in single-GPU /
single-node mode.

\subsection{Ray Queue Cycling} \label{sec:rendering}
Barney uses NVIDIA OptiX to ray-trace the scene data. When used in multi-GPU
distributed mode, internally, the CUDA multi-device API gets used, allowing
Barney to optimize the data movements necessary to render the scene. The system
is optimized to make optimal use of high-bandwidth interconnects like NVIDIA
NVLink. Barney also has an MPI-distributed mode as discussed in~\cite{dpanari}
that we do not use in our framework though.

We note the importance of a GPU-parallel distributed low-level ray tracing
library for our use case. To our knowledge, no other library with a similar
data model exists that allows for the co-existence of (instanced) surfaces and
volumes, with shared material libraries and similar abstractions as ANARI's.
The closest to that is OSPRay, which targets CPUs and relies on MPI for data
parallelism; OSPRay's distributed renderer however only supports ray casting,
while Barney implements a full path tracer.


An important property of how Barney's path tracer is implemented internally
is how it traces rays across GPU boundaries. A traditional school of
thought on distributed-parallel ray tracing advocated that ray tracers must
minimize the amount of rays copied from one GPU to another at all costs. The
ray queue cycling method described in~\cite{rqs} proposed that ray tracers
do not even optimize those costs but instead commit to always tracing every ray
on every processor.

The $N$ GPUs together hold the whole data set, and initially, upon frame
rendering, every GPU creates a camera ray and light path for a $\frac{1}{N}$
fraction of the frame's pixels. Once each GPU has traced its rays, it sends them
to its next neighbor, while simultaneously receiving the whole ray queue of its
direct neighbor in a ring topology. No matter the amount of GPUs, the overall
bandwidth required is always proportional to $N$, which is a key observation
for this method. That only leaves the constant cost of always sending and
receiving the whole ray queue, in one round per path tracing bounce and $N$
cycles per round so that each ray eventually was traced on every GPU. Those
constant costs depend on the bandwidth and latency of the interconnect, and
allow for real-time frame rates when using advanced technology such as NVIDIA
NVLink and NVSwitch that provide an order of magnitude more bandwidth than
PCIe.

The advantage of every ray eventually being traced on every GPU is that this
lifts the burden off the shoulders of the user and application having to find an
optimal data distribution; the app is free to just distribute the data as it
sees fit, e.g., in a round-robin fashion or with simple spatial split
heuristics that optimize for other factors, such as how well the data can be
accommodated in memory, for rebuild performance, but not for reducing the ray
workload. This is key to the method we propose. For a generic render
graph---say one that hosts a number of geometries with different sizes; an
additional number of volumes, potentially in the presence of instances or even
animation, splitting the data in an optimal way to reduce the ray workload is
complicated. With ray queue cycling, the quality of the splits is irrelevant
though: partitioned objects are allowed to overlap in any way; as the cost for
tracing all the rays is already realized, and with an optimized kernel library
like OptiX, the performance impact of a loosely bounding BVH root node is negligible. By not
having to care about the surface area and the resulting number of ray
intersections, we can instead devise an algorithm that solely optimizes for
memory packing properties and construction performance, such as the one
proposed in \cref{sec:builder}.

\section{Applications and Use Cases}
\begin{figure*}
  \setlength\tabcolsep{.5ex}
  \centering
  \begin{tabular}{ccc}
      \includegraphics[width=.32\textwidth]{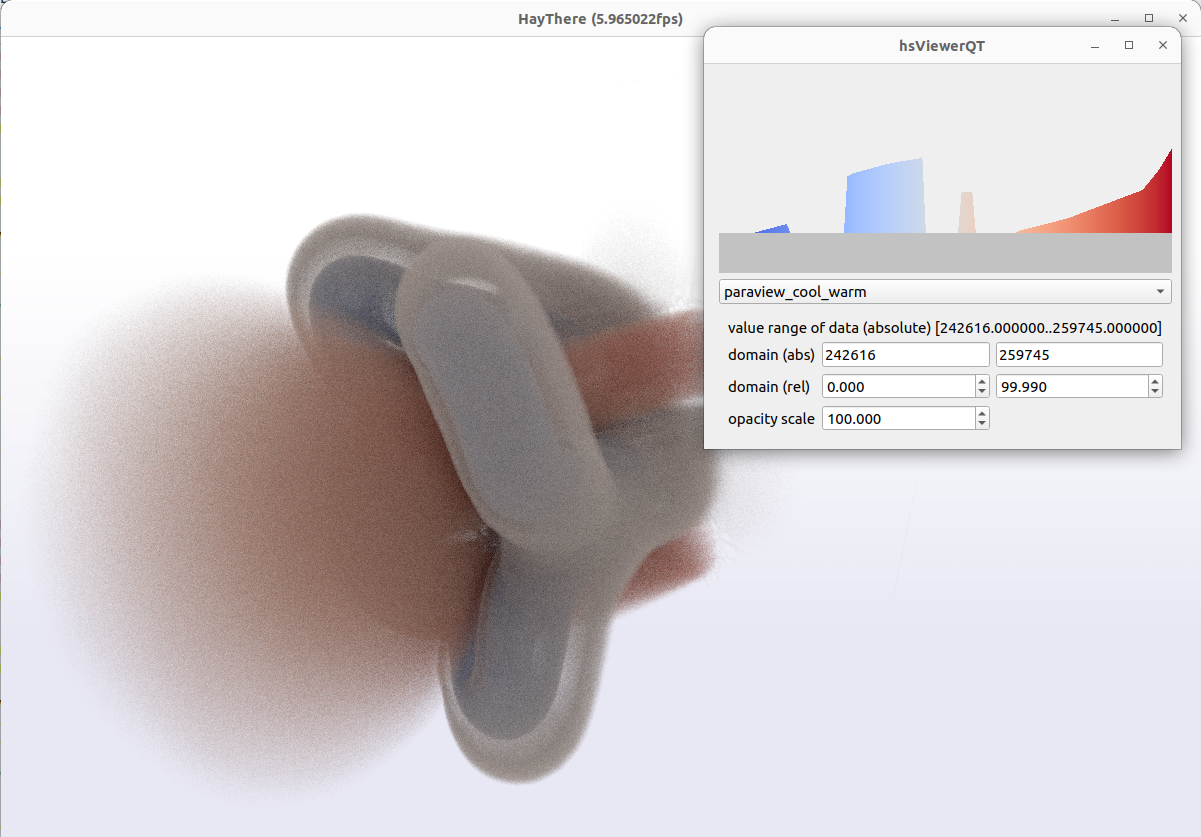}&
      \includegraphics[width=.32\textwidth]{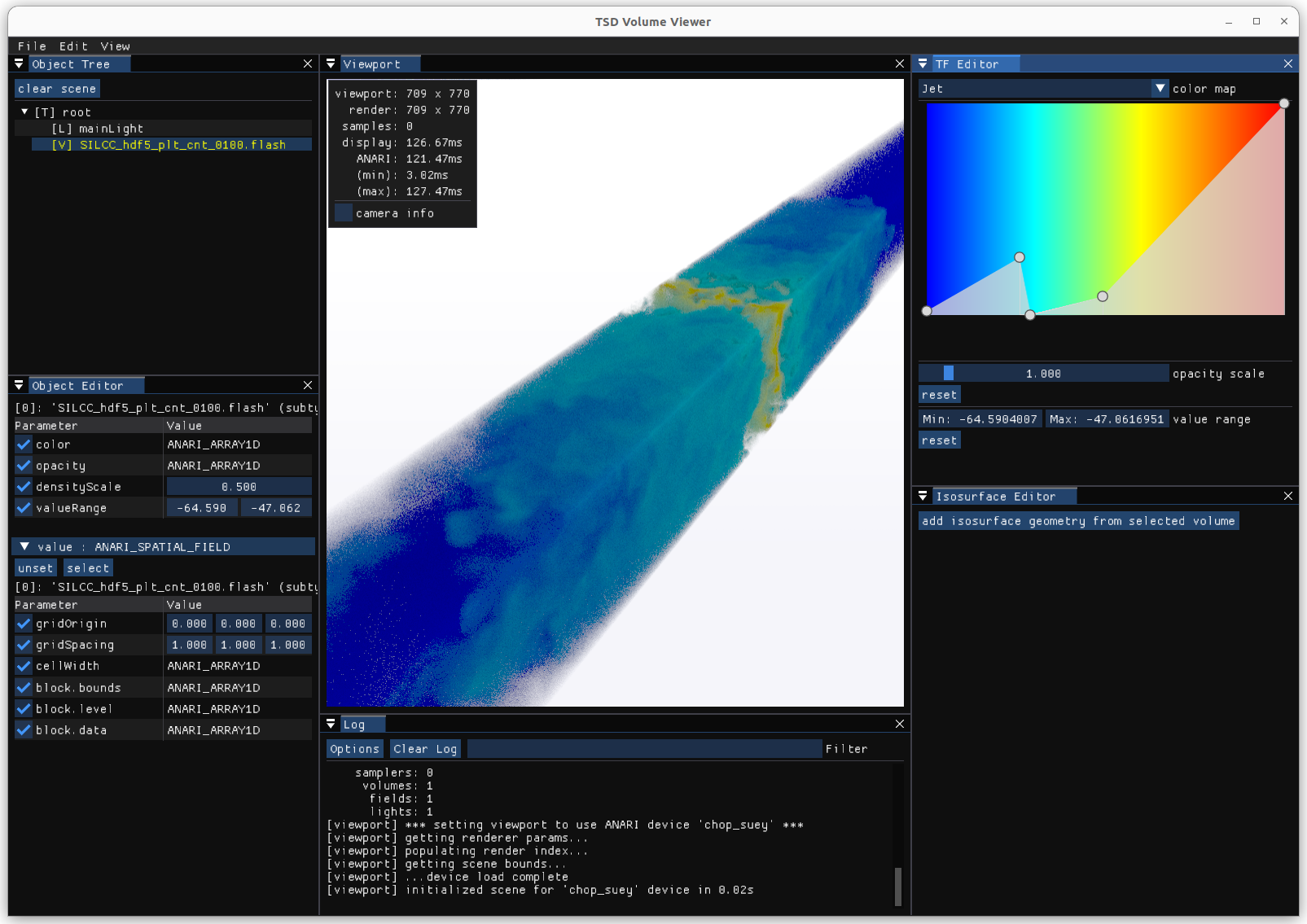}&
      \includegraphics[width=.32\textwidth]{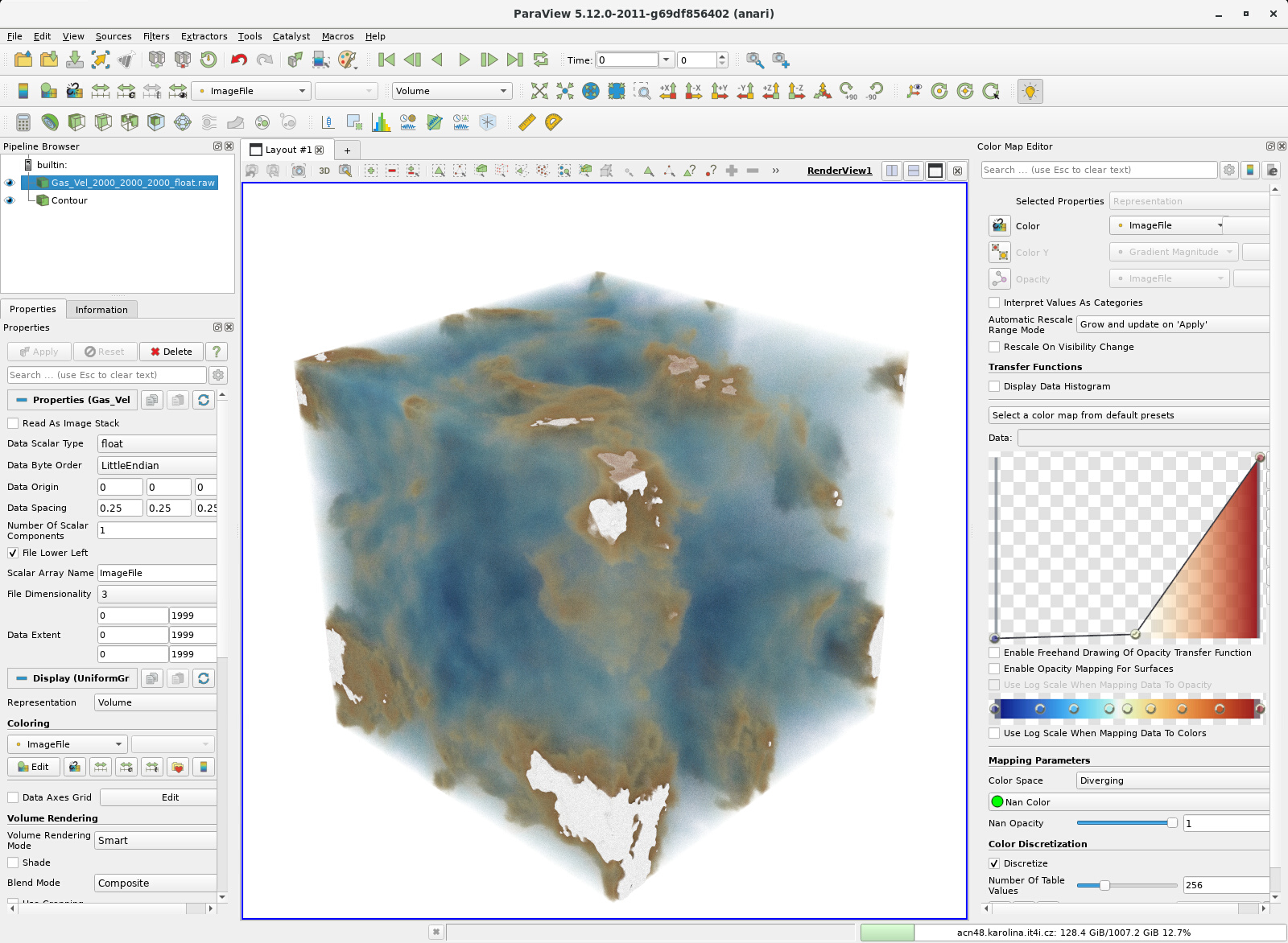}
      \\
      \textsf{\small HayStack}
      &
      \textsf{\small Vela}
      &
      \textsf{\small ParaView}
      \\
  \end{tabular}
  \vspace{0em}
  \caption{\label{fig:apps}%
    Test applications for our ANARI back-end. Left: unstructured volume
    rendering in \code{HayStack}. Middle: AMR volume rendering in {Vela}.
    Right: rendering of large structured volumes plus isosurface triangle mesh
    in ParaView. All these apps use single processes, no MPI,  and
    automatically distribute their data to multiple GPUs, proving that
    our framework is effective and easy to use.
    \vspace{-1em}
  }
\end{figure*}
The first metric to assess if our method is successful is that it runs in
multiple applications and on numerous types and combinations of data. We use
the following applications to prove point one, and in \cref{sec:eval} we
provide benchmark results on various combinations of data sets, thereby
effectively proving point two.

\subsection{Front-Ends}
\noindent\textbf{HayStack} is an application layer adding data and
multi-process handling on top of ANARI. HayStack comes with a viewer app that
has simple controls for camera manipulation and transfer function editing.
HayStack also implements the DP-ANARI paradigm with its required
synchronization points.

\noindent\textbf{Vela} is a suite of visualization apps on top of ANARI, developed by
NVIDIA. It provides more complex controls to interact with volumes than
HayStack does, including abstractions to manipulate the ANARI render graph. The
apps from this suite do not support data parallel rendering.

\noindent\textbf{ParaView}~\cite{paraview} is a standard visualization system by
Kitware. ANARI integration into VTK and ParaView has been presented by Wald et
al.~\cite{dpanari}. We use the extensions provided by the authors to render
sci-vis data in ParaView.

Screenshots of our three test apps are shown in \cref{fig:apps}. We use these
to evaluate our framework by implementing use cases involving different
geometry and volume types. For that, we use the following data sets.
\begin{figure*}
  \setlength\tabcolsep{.5ex}
  \centering
  \begin{tabular}{cccc}
      \includegraphics[width=.32\textwidth]{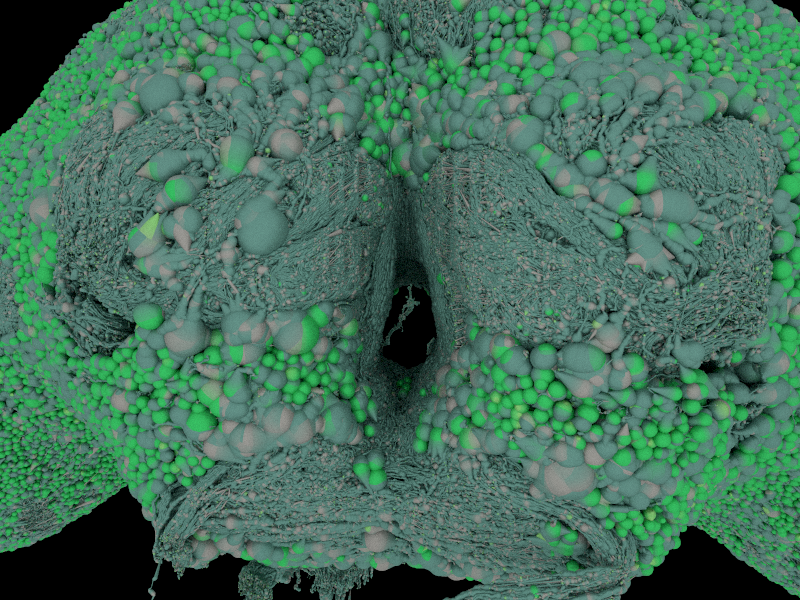}&
      \includegraphics[width=.32\textwidth]{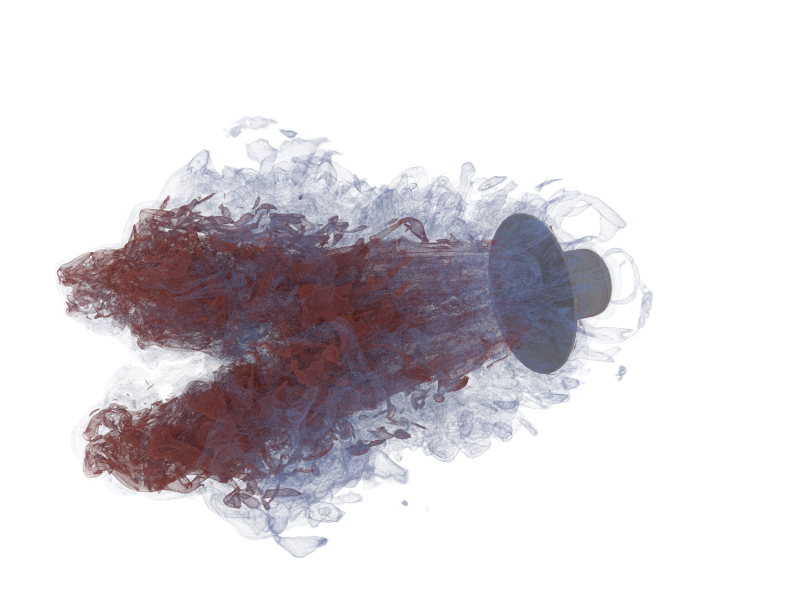}&
      \includegraphics[width=.24\textwidth]{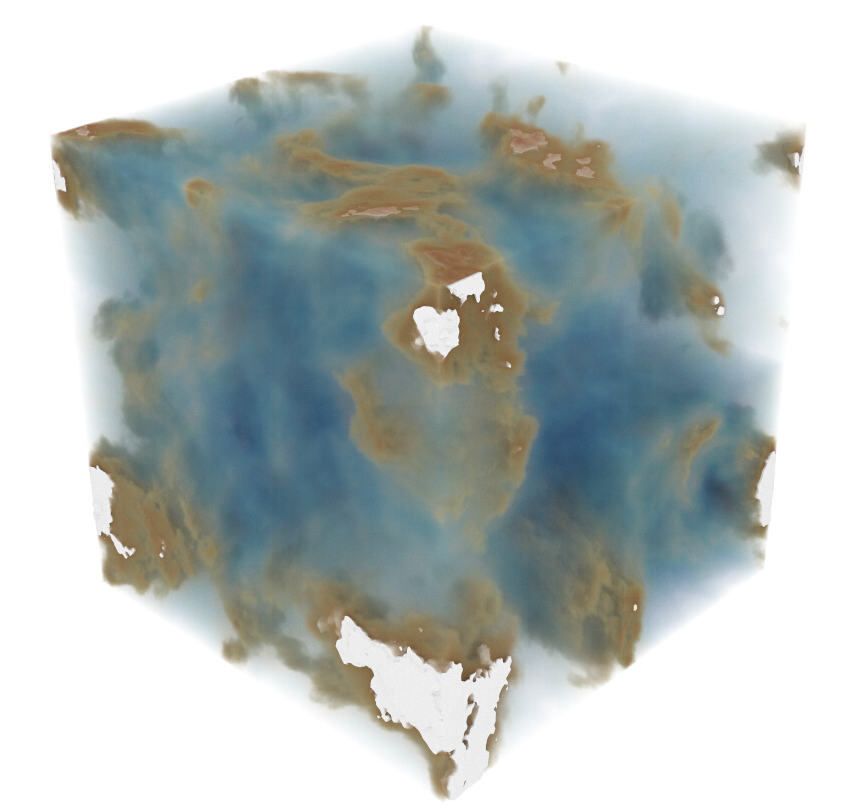}
      \\
      \textsf{\small Drosophila Whole-Brain Connectome}
      &
      \textsf{\small NASA Mars Lander}
      &
      \textsf{\small Cosmological Gas Particle Simulation}
      \\
  \end{tabular}
  \vspace{0em}
  \caption{\label{fig:models}%
    Our test data sets. Left: Drosophila whole-brain connectome consisting of
    730~M curve segments. Middle: NASA Mars lander, about 800~M finite elements
    across 72~parts. Right: Gas particle simulation,
    resampled to different structured grid sizes.
    \vspace{-2em}
  }
\end{figure*}

\subsection{Data Sets}
\textbf{Drosophila Whole Brain} data set~\cite{droso} is the whole-brain
connectome of an adult female drosophila (cf. \cref{fig:teaser} and
\cref{fig:models}a). This data set has recently been published under a Creative Commons license. The connectome consists of millions of neurons and their
connections; geometrically, the neurons have different radii so that the
connectome can be represented as ANARI curves. The data set is labeled, giving
us colors per curve vertex.

\textbf{NASA Mars Lander} is a CFD simulation data set consisting of finite
elements~\cite{Jones2019marslander}. The Mars lander compressive flow was
simulated using the Fun3D solver~\cite{Fun3DManual}. We visualize the vorticity
magnitude with unstructured mesh volume rendering. The version we use is
comprised of 72 files, each holding the simulation data of one rank.  The whole
data set comprises 766~M tetrahedra, 32~M wedges, 48~K pyramid elements, plus
triangle boundary mesh.

\textbf{Gas Particle Simulation} is a simulation of cosmological boxes. These
are cubic volumes of space used to model the evolution of a portion of the
Universe across cosmic time. The simulations focus on reproducing the
Universe's large-scale structure and statistical characteristics. The
cosmological box shown here represents a $25~Mpc$ section of the Universe,
containing roughly $N=12\times10^9$ gas particles. The cosmological box was
produced using the Charm N-body GrAvity solver ChaNGa~\cite{changa}.

\begin{figure}[ht]
\begin{center}
  \includegraphics[width=.49\columnwidth]{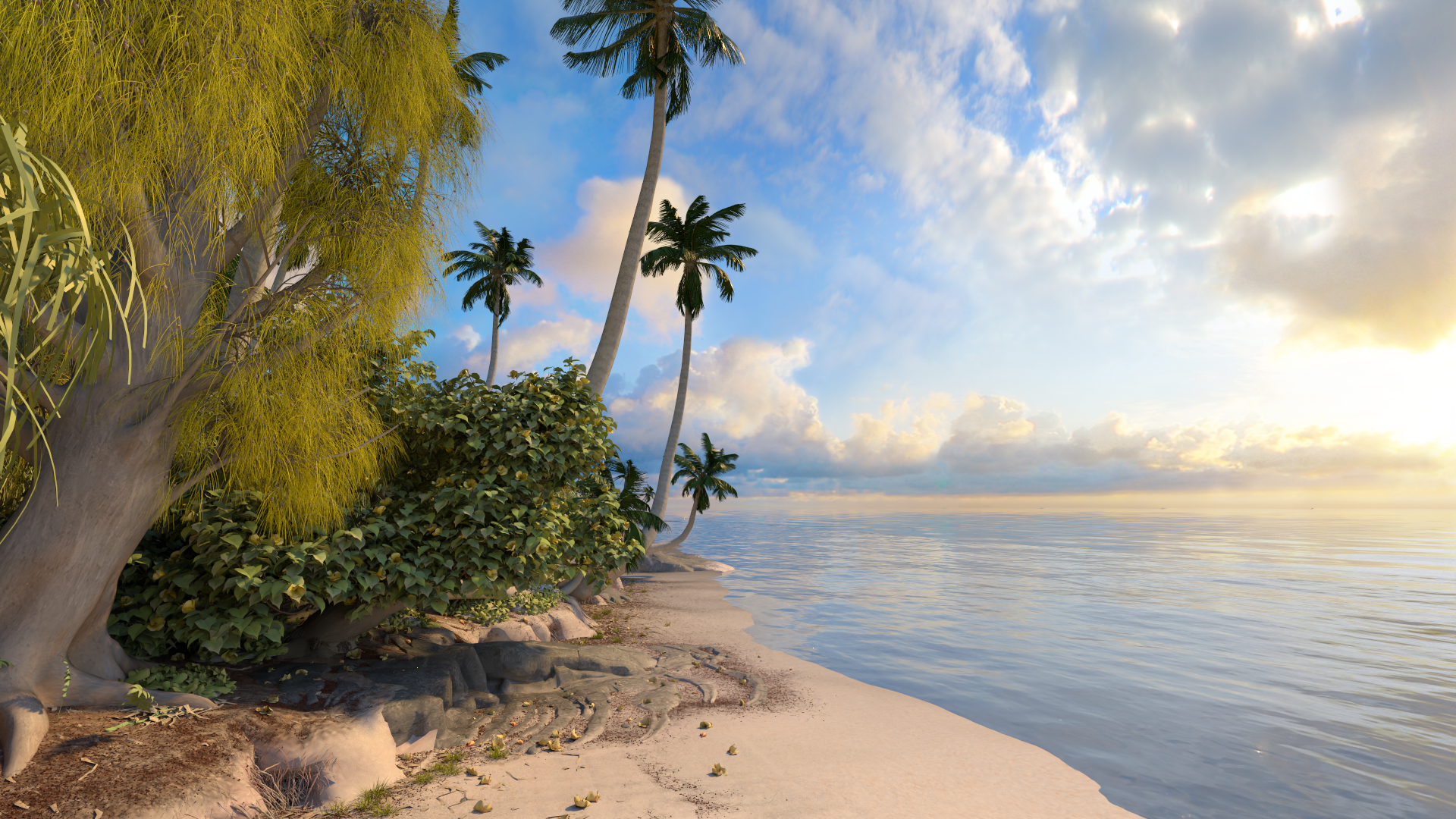}
  \includegraphics[width=.49\columnwidth]{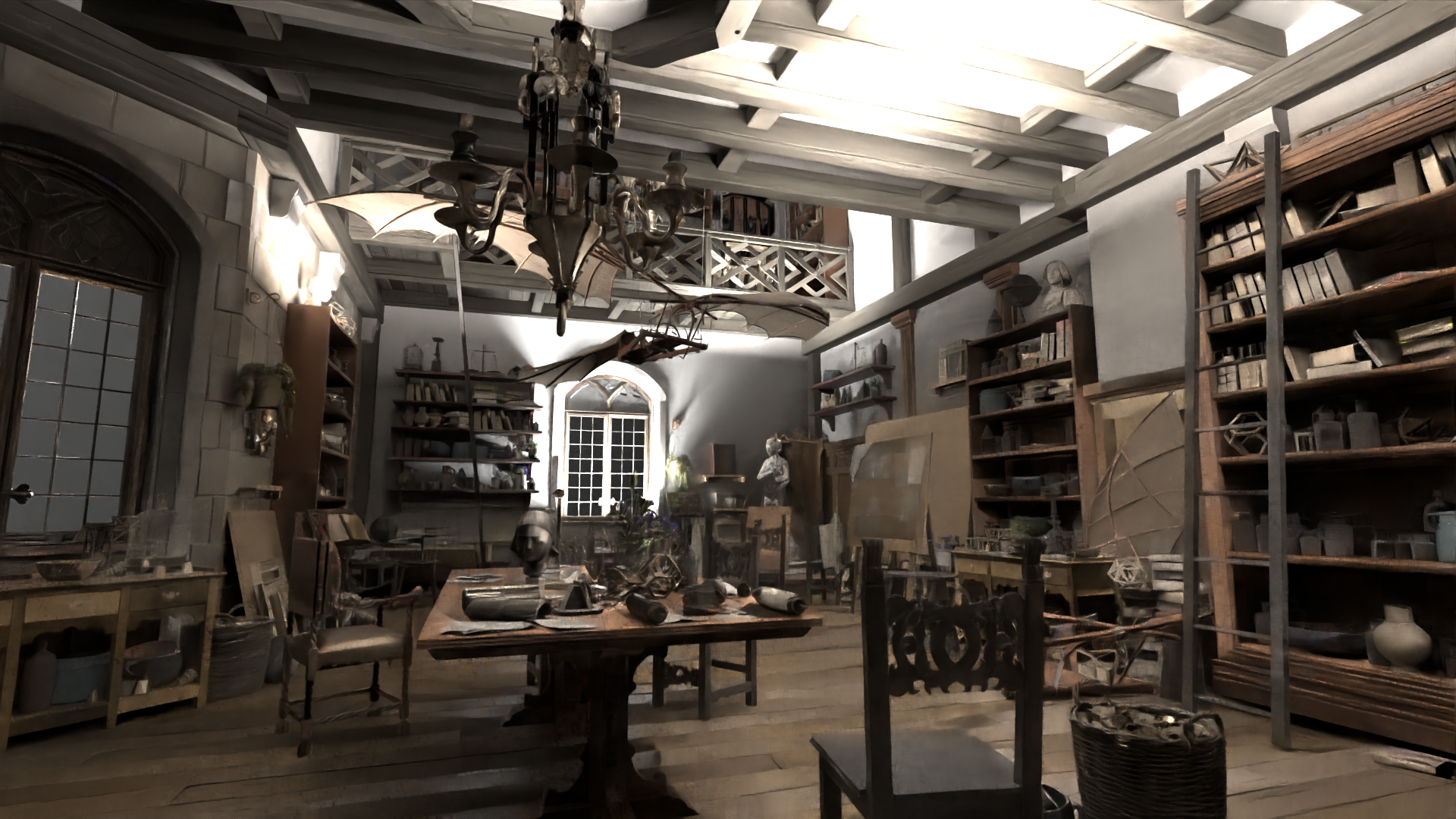}
\end{center}
\vspace{-1em}
\caption{\label{fig:vfx}%
Automatic splitting for Disney's Moana Island scene, rendered on four NVIDIA
GB~200 GPUs (left), and for the da Vinci Workshop USD scene, rendered
on three GB~200 GPUs (right).
}
\vspace{-1em}
\end{figure}
To stress-test our implementation with complex scenes used in visual effects
(VFX) style rendering, we also include two typical production assets:
\textbf{Disney's Moana Island} scene~\cite{moana}, and the \textbf{da Vinci Workshop} scene~\cite{davinci},
both of which are freely available for research purposes as USD files. Moana
consists of over 90~M triangles and quads, and over 28~M instances. The
workshop scene is so complex because it includes hundreds of 4K textures.
Renderings of the two scenes are shown in \cref{fig:vfx}.

\section{Evaluation} \label{sec:eval}
The most compelling reason for our approach is transparency and convenience, so
the fact that ``it just works'' with the multitude of test apps and
non-trivial large test data sets is the first benchmark in itself for our framework to pass.
When run in single-process mode, all our test apps are able to
distribute the provided data on a given number of GPUs if the data can fit into
the GPUs' memory as a whole. We provide a detailed analysis, including runtime
and memory performance when using our framework for different scientific
visualization scenarios.

\subsection{Hardware Setup}
We evaluate our framework on different multi-GPU systems. The following setups
are available to us:

\textbf{NVIDIA~A30 system:} four NVIDIA~A30 GPUs, 24~GB memory per GPU,
connected over PCIe, dual-socket AMD EPYC 9654 96-Core CPUs, 1.5~TB DDR4 main
memory.

\textbf{NVIDIA~A100 system:} eight NVIDIA~A100 GPUs with 40~GB memory each;
NVIDIA \code{NVLink}, dual-socket AMD EPYC 7763, 64-Core CPUs, and 1024~GB
DDR4 main memory.

\textbf{NVIDIA~H100 system:} four NVIDIA~H100 GPUs, 96~GB memory per GPU,
connected with \code{NVLink} \code{NV6} (combined bandwidth of $6\times$
100~GB/s for GPU-to-GPU communication), dual-socket AMD EPYC 9454 48-Core CPUs,
and a total of 1.5~TB main memory.

\subsection{Comparing Split Heuristics}
\begin{figure}[ht]
\begin{center}
  \includegraphics[width=.49\columnwidth]{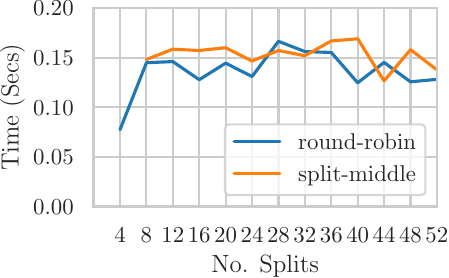}
  \includegraphics[width=.49\columnwidth]{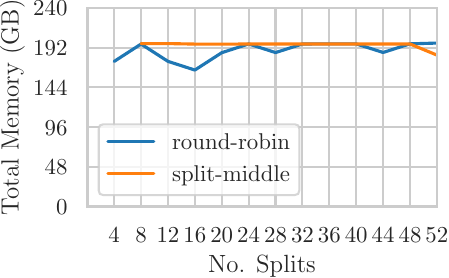} \\
    \includegraphics[width=.49\columnwidth]{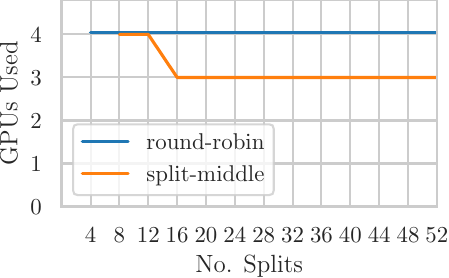}
  \includegraphics[width=.49\columnwidth]{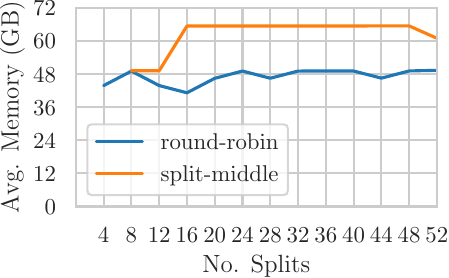}
\end{center}
\vspace{-1em}
\caption{\label{fig:drosophila-results}%
 Comparison of split heuristics using the Drosophila dataset on the $4\times$
 NVIDIA~H100 system. The data is pre-partitioned into multiple splits using the
 split-middle and equal-size methods. The graphs at the top depict frame rates
 and total (peak) memory usage across all GPUs and for different split counts.
 The bottom graphs show the number of GPUs (left) and the average memory used
 per GPU (right).
}
\vspace{-1em}
\end{figure}
\begin{figure}[ht]
\begin{center}
  \includegraphics[width=.98\columnwidth]{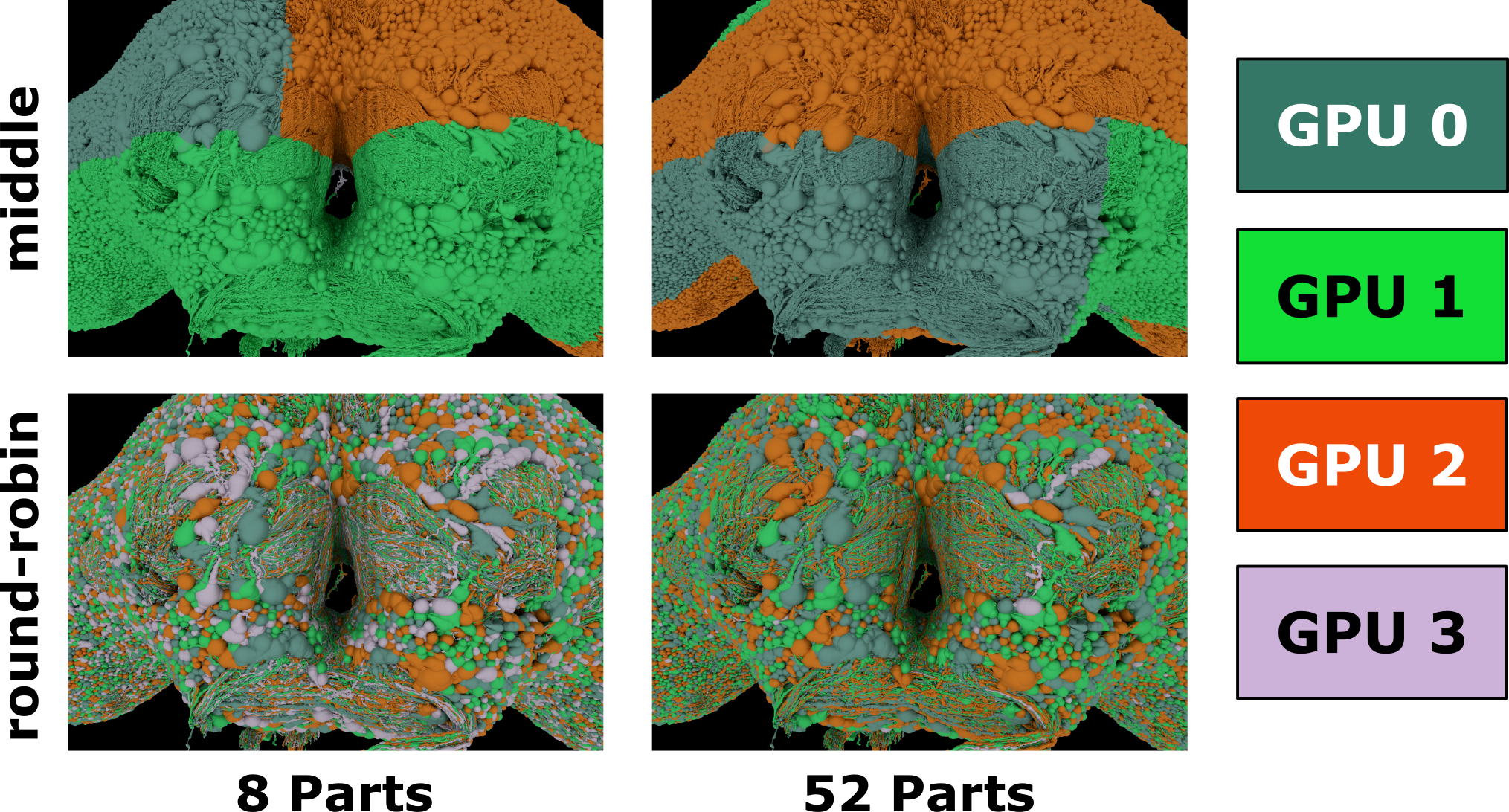}
\end{center}
\vspace{-0.5em}
\caption{\label{fig:drosophila-gpu-assignment}%
  GPU assignment for the Drosophila dataset. Top: split-middle heuristic with
  8 resp.\ 52 splits. Bottom: round-robin assignment. Although the round-robin
  assignment's spatial arrangement is random, both partitions exhibit roughly
  the same rendering performance (cf. \cref{fig:drosophila-results}).
}
\vspace{-1em}
\end{figure}

We evaluate the effect of different split heuristics on the performance of our
framework. Our hypothesis is that the split heuristics have a minor influence
on rendering times and memory usage; i.e., the outcome of our experiments will be 
positive if different splits exhibit roughly the same performance. For this
experiment, we render the Drosophila brain on the NVIDIA~H100 system. Barney and
OptiX turn this data set into roughly 200~GB of data. Barney implements curves
with a capsule primitive type (cones with rounded end points), with vertex
colors and attributes, and an OptiX AABB user-defined primitive type for the
ray intersection test. On the data center GPUs we use, OptiX has to resort to
using a software BVH to accelerate intersections; our measurements show that
OptiX's software BVH layout results in higher memory consumption than a
comparable RTX-accelerated BVH.

In our experiment, we pre-partitioned the data set as described in
\cref{sec:presplit} using a split-middle heuristic as well as a heuristic
evenly distributing the primitives across the resulting splits in a round-robin
fashion. We experiment with different numbers of splits. We configured the
splitter to pre-partition the data into a pre-defined number of objects,
ranging from 4 to 52. The resulting GPU assignment is shown in
\cref{fig:drosophila-gpu-assignment}. We specifically point out the random
distribution when using the round-robin assignment.

The results of our experiments are shown in \cref{fig:drosophila-results}. We
observe that the frame rates do not vary significantly. This confirms our
hypothesis, given how different the spatial arrangements of the two partitioning
heuristics are in this case. We, however, observe that the spatial splits allow
the bin packer to fit the data more tightly onto the GPUs and that when
splitting into 12 or more parts the data fits onto three instead of four GPUs.

\subsection{Comparison with DP-ANARI}
\begin{figure}[ht]
\begin{center}
  \includegraphics[width=.49\columnwidth]{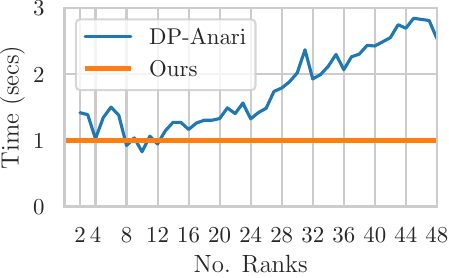}
  \includegraphics[width=.49\columnwidth]{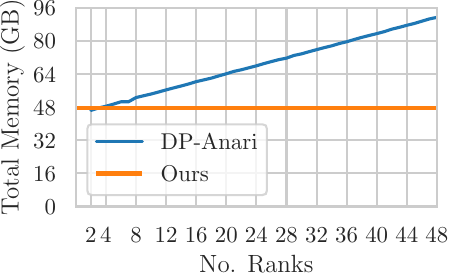}
\end{center}
\vspace{-1em}
\caption{\label{fig:lander-results}%
  Comparison of our framework vs.\ Wald et al.'s ``DP-ANARI''
  framework~\cite{dpanari}. We run the Mars lander on the $4\times$ NVIDIA~A30
  system. Our framework runs in a single process and distributes the data
  ideally. With DP-ANARI we oversubscribe the four GPUs with MPI processes and
  obtain the frame rates on the left side and the total (peak) GPU memory usage
  across all GPUs on the right-hand side of the figure.
}
\vspace{-1em}
\end{figure}
We used the Mars lander data set to compare our framework against DP-ANARI on a
single multi-GPU node. The lander data set is distributed across 72 per-rank
data files. When loading these into the ANARI render graph, they will be converted
to 72 individual unstructured fields, each small enough so that the
pre-splitter will not subdivide them further. This allows us to run a number of
tests using the \code{HayStack} app on the NVIDIA~A30 system.

Since the data is pre-partitioned, in this case it is easier than in other cases
to visualize the data using MPI and DP-ANARI, by passing each rank one of the 72
files. In order to do that, the user's only option, though, is to oversubscribe by using
more MPI processes than GPUs. We started by spawning 72 MPI processes, to find
that we ran out of GPU memory on our system. We then experimentally found the
maximum number of processes possible to be 48, and manually merged the files to
also total a number of 48 data files; now the data fit into the total of
$4\times$ 24~GB GPU memory when oversubscribing the system with MPI. Given that
we now manually merge the data files anyway, we decided to run a series of tests to
compare the performance of runtime and memory as a function of the number of MPI
ranks, presented in \cref{fig:lander-results}.

We note that our framework compares favorably with the configurations that use
one or only very few ranks per GPU. Oversubscribing GPUs with DP-ANARI comes
with severe memory overhead, so that we would eventually have to use more
compute nodes to accommodate the data. Oversubscription also comes with a high
performance penalty. Our framework relieves the user of manually merging files
and finding optimal communication group sizes. On a single multi-GPU node, our
approach is therefore generally preferable to DP-ANARI.

\subsection{Scaling in Data Set Size}
\begin{figure}[ht]
\begin{center}
  \includegraphics[width=.49\columnwidth]{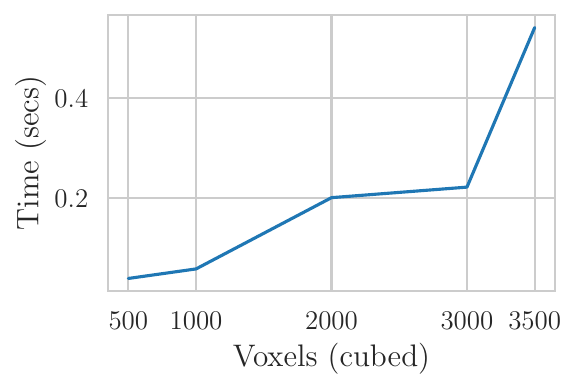}
  \includegraphics[width=.49\columnwidth]{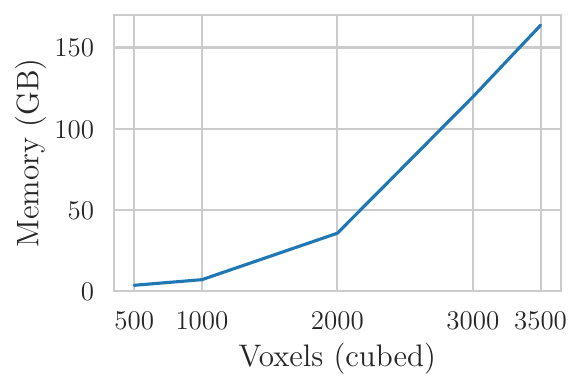} \\
    \includegraphics[width=.49\columnwidth]{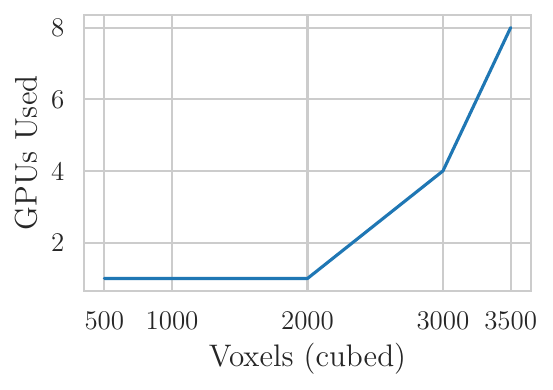}
  \includegraphics[width=.49\columnwidth]{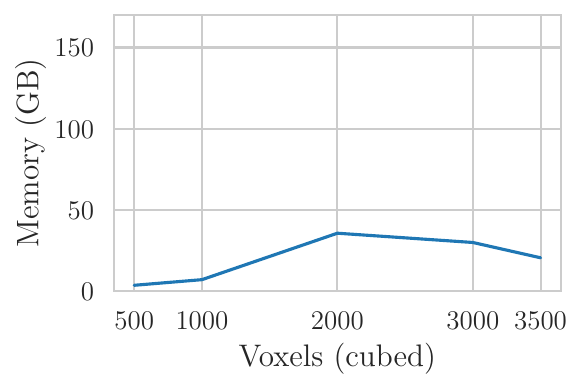}
\end{center}
\vspace{-1em}
\caption{\label{fig:structured-results}%
  Structured volume rendering and isosurface in ParaView, on the $8\times $
  NVIDIA~A100 system, scaling in the number of voxels. Top left: rendering
  times. Top right: total memory usage (peak) across eight GPUs. Bottom left:
  number of GPUs used. Bottom right: average memory usage (peak) per GPU.
}
\vspace{-1em}
\end{figure}
\begin{figure}[ht]
\begin{center}
  \includegraphics[width=.98\columnwidth]{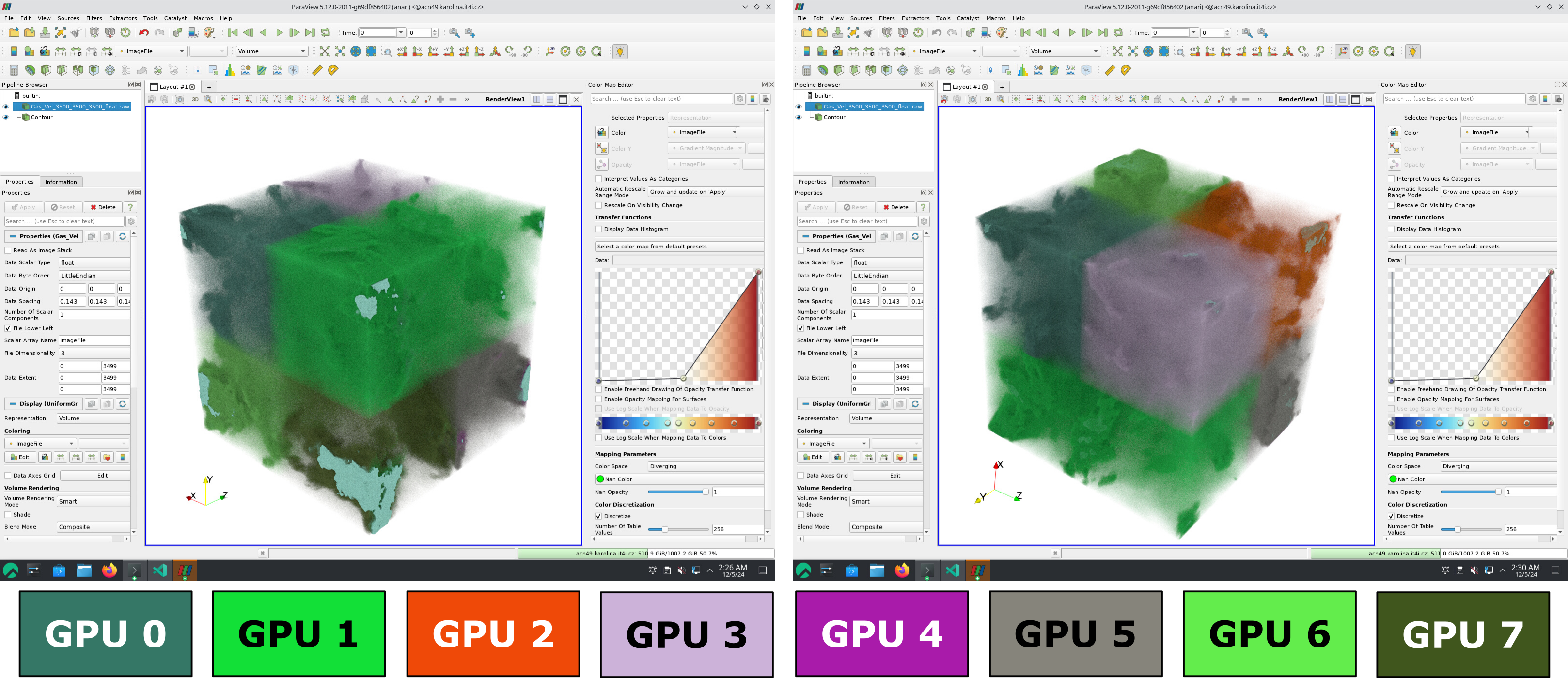}
\end{center}
\vspace{-0.5em}
\caption{\label{fig:structured-gpu-assignment}%
  GPU assignment for a $3500^3$ (160~GB) volume data set to eight GPUs (viewed
  from two different angles). Structured-regular grid partitions are required
  to be boxes.
}
\vspace{-1em}
\end{figure}
For this test, we use the gas particle simulation data set and voxelize it so
the data topology becomes a structured grid; this gives us control over the
size of the resulting volume data set. We create four grids of size
$\{500,1000,2000,3000,3500\}^3$, where each voxel stores a 32-bit floating
point value. This results in approximately $0.5~GB$, $4~GB$, $32~GB$, $108~GB$, and
$172~GB$ data sizes, respectively. We also include an isosurface extracted from
the data in the ParaView scene graph that ANARI will render as a triangle
geometry.

We show an exemplary GPU assignment in \cref{fig:structured-gpu-assignment}.
For structured volume data, the splitter generates boxes; multiple boxes can
be assigned to one GPU, though. We present the results of our experiments in
\cref{fig:structured-results}. We see that the two larger volumes ($108~GB$ and
$172~GB$) are assigned to four and eight GPUs, respectively.


\section{Discussion}
Sci-vis applications traditionally used the CPU to execute their post-processing
pipeline and a (single) GPU to render the result. Typical graphic workstations
would have roughly an order of magnitude more CPU than GPU memory. This has
changed in recent years. Compute nodes available in data centers or as cloud
servers these days have multiple GPUs; often, the GPUs are also used to run
simulations or parts of the post-processing pipeline, e.g., contouring or
particle tracing algorithms. This imposes the burden of having to partition and
assign the data to GPUs on the apps and their users. Doing so is non-trivial;
it is non-trivial if the data consist of single, very large objects, but it is
all the more non-trivial if these objects are nodes of a render graph with
arbitrary branching.

The algorithm we propose to render such data in parallel on multi-GPU systems,
with an automatic assignment that is transparent to the app and its users, is
elegant because we do not have to care about how exactly we distribute the data
to the GPUs. We need to ascertain that the data fits into the combined memory
of the available GPUs (and does not overflow a single one), but apart from that, we
are free to assign the data the way we want to. This allows us to trivially
pre-partition very large objects and then traverse the render graph and
round-robin assign them to the available GPUs.

In our evaluation, we have concentrated on static data and relatively simple
render graphs. Our framework supports instancing, but we did not perform an
in-depth analysis apart from proof that it works---as shown at the example of
the Moana scene---as instancing is of minor relevance in sci-vis. We point out,
though, that animation is trivial to support within our framework: to ANARI,
animated scenes are indistinguishable from scenes that just contain multiple
geometry or volume objects. The semantics of animation are implemented within
the app that initially commits all the data objects to ANARI and then just
changes references to those in the render graph; e.g., the app may upload $N$
spatial fields; these fields are presented to ANARI (and subsequently to our
back-end). The app will also commit a single volume, and each time when
rendering a new frame, just cycle through and assign the next field to that
volume. Our partitioner, when given this kind of data, will just round-robin
assign the spatial fields to as many GPUs as required, just as it would with
any other render graph. Again, all that will happen automatically, and
transparent to the user.

\section{Conclusion}
We presented a framework and paradigm for sci-vis apps to render large data on
multi-GPU systems in ANARI. The main benefit is that the app and their users
interact with the multi-GPU system as though it only comprises a single GPU.
This is a significant advantage over prior approaches that require exquisite
knowledge of the data rendered and of its spatial arrangement. The algorithms
we use are simple and elegant because of the way that rays interact with the
data. Our system provides high-quality interactive path tracing with effects
like soft and ambient occlusion shadows or diffuse reflection. We presented the
outcome of various experiments that demonstrate the effectiveness and
efficiency of this framework in comparison to other well-established
approaches.


\bibliographystyle{eg-alpha-doi}  
\bibliography{main}

@INPROCEEDINGS{dpanari,
  author={Wald, Ingo and Zellmann, Stefan and Amstutz, Jefferson and Wu, Qi and Griffin, Kevin and Jaros, Milan and Wesner, Stefan},
  booktitle={Proceedings of the IEEE 14th Symposium on Large Data Analysis and Visualization},
  series = {LDAV~'24},
  title={{Standardized} {Data}-{Parallel} {Rendering} {Using} {ANARI}},
  year={2024},
  pages={23-32},
  doi={10.1109/LDAV64567.2024.00013}}

@article{optix,
  title={{OptiX}: {A} {General} {Purpose} {Ray} {Tracing} {Engine}},
  author={Parker, Steven G and Bigler, James and Dietrich, Andreas and Friedrich, Heiko and Hoberock, Jared and Luebke, David and McAllister, David and McGuire, Morgan and Morley, Keith and Robison, Austin},
  journal={ACM Transactions on Graphics (Proceedings of ACM SIGGRAPH)},
  volume = {29},
  number = {4},
  note = {{Article no. 66, 13 pages}},
  year={2010},
  doi = {10.1145/1778765.1778803}
}

@ARTICLE {anari,
author = {Stone, John E and Griffin, Kevin and Amstutz, Jefferson and DeMarle, David E and Sherman, William R and G{\"u}nther, Johannes},
journal = {Computing in Science \& Engineering},
title = {{ANARI: A 3-D Rendering API Standard}},
year = {2022},
volume = {24},
number = {02},
doi = {10.1109/MCSE.2022.3163151},
}

@misc{visrtx,
author={Jefferson Amstutz},
title={{VisRTX: A NVidia OptiX based implementation of ANARI}},
  year =         "2024",
  url =          "https://github.com/NVIDIA/VisRTX",
  note = "{Accessed: 20 February 2025}",
}

@misc{barney,
author={{NVIDIA Corp.}},
title={{Barney - A Multi-GPU (and optionally, Multi-Node) Implementation of the ANARI Rendering API}},
  year =         "2026",
  url =          "https://github.com/NVIDIA/barney",
  note = "{Accessed: 1 December 2026}",
}

@article{ospray,
  title = {{{OSPRay}} \textendash{} {{A CPU Ray Tracing Framework}} for {{Scientific Visualization}}},
  journal = {IEEE Transactions on Visualization and Computer Graphics},
  author = {Wald, Ingo and Johnson, Greg P. and Amstutz, Jefferson and Brownlee, Carson and Knoll, Aaron and Jeffers, Jim and G{\"u}nther, Johannes and Navr{\'a}til, Paul},
  volume = {23}, 
  number = {1}, 
  pages = {931-940}, 
  year = {2017},
}

@article{rqs,
author = {Wald, Ingo and Jaro{\v{s}}, Milan and Zellmann, Stefan},
title = {{Data} {Parallel} {Multi}-{GPU} {Path} {Tracing} using {Ray} {Queue} {Cycling}},
journal = {Computer Graphics Forum},
volume = {42},
number = {8},
note = {{Article no. e14873, 11 pages}},
doi = {https://doi.org/10.1111/cgf.14873},
year = {2023}
}

@inproceedings{islands,
author={S Zellmann and I Wald and J Barbosa and S Demirci and A Sahistan and U Gudukbay},
title={{Hybrid} {Image-/Data-Parallel} {Rendering} {Using} {Island} {Parallelism}},
booktitle={Proceedings of the IEEE 12th Symposium on Large Data Analysis and Visualization},
series = {LDAV~'22},
year=2022,
doi="10.1109/LDAV57265.2022.9966396",
}

@article{droso,
	author = {Dorkenwald, Sven and Matsliah, Arie and Sterling, Amy R. and Schlegel, Philipp and Yu, Szi-chieh and McKellar, Claire E. and Lin and others},
	date = {2024/10/01},
	doi = {10.1038/s41586-024-07558-y},
	id = {Dorkenwald2024},
	isbn = {1476-4687},
	journal = {Nature},
	number = {8032},
	pages = {124--138},
	title = {Neuronal wiring diagram of an adult brain},
	url = {https://doi.org/10.1038/s41586-024-07558-y},
	volume = {634},
	year = {2024}}

@Book{vtkBook,
  author    = {Will Schroeder and Ken Martin and Bill Lorensen},
  title     = {{The} {Visualization} {Toolkit} ({4th} ed.)},
  publisher = {Kitware},
  year      = {2006},
  isbn      = {978-1-930934-19-1},
}

@ARTICLE{equalizer,
  author={Eilemann, Stefan and Makhinya, Maxim and Pajarola, Renato},
  journal={IEEE Transactions on Visualization and Computer Graphics}, 
  title={{Equalizer}: {A} {Scalable} {Parallel} {Rendering} {Framework}}, 
  year={2009},
  volume={15},
  number={3},
  pages={436-452},
  doi={10.1109/TVCG.2008.104}}

@inproceedings{galaxy,
  author={Abram, Greg and Navrátil, Paul and Grossett, Pascal and Rogers, David and Ahrens, James},
  booktitle={Proceedings of the IEEE 8th Symposium on Large Data Analysis and Visualization}, 
  series = {LDAV~'18},
  title={{Galaxy}: {Asynchronous} {Ray} {Tracing} for {Large} {High}-{Fidelity} {Visualization}}, 
  year={2018},
  pages={72-76},
}

@article{brix,
author={Ingo Wald and Steven G Parker},
title={{Data Parallel Path Tracing with Object Hierarchies}},
year = {2022},
journal={Proceedings of the ACM on Computer Graphics and Interactive Techniques},
volume=5,
number=3,
doi={10.1145/3543861},
}

@misc{Jones2019marslander,
  title = {{Summit} {Supercomputer} {Simulates} {How} {Humans} {Will} {Brake} {During} {Mars} {Landing}},
  author = "Katie E. Jones",
  year = "2019",
  month = "October",
  institution = {Oak Ridge National Laboratory},
  howpublished = {\url{https://www.ornl.gov/news/summit-simulates-how-humans-will-brake-during-mars-landing}},
}

@misc{Fun3DManual,
 title = {{Fun3D} {Manual}},
 author = {NASA},
 note = {{Available at \url{https://fun3d.larc.nasa.gov/}, 
 Accessed: 20 February 2025}}
}

@INPROCEEDINGS{changa,
  author={Jetley, Pritish and Gioachin, Filippo and Mendes, Celso and Kale, Laxmikant V. and Quinn, Thomas},
  booktitle={Proceedings of the IEEE International Symposium on Parallel and Distributed Processing},
  title={{Massively} parallel cosmological simulations with {ChaNGa}},
  year={2008},
  pages={1-12},
  doi={10.1109/IPDPS.2008.4536319}}

@article{molnar1994sortingclass,
  author={Molnar, S. and Cox, M. and Ellsworth, D. and Fuchs, H.},
  journal={IEEE Computer Graphics and Applications},
  title={{A} {Sorting} {Classification} of {Parallel} {Rendering}}, 
  year={1994},
  volume={14},
  number={4},
  doi = {10.1109/38.291528}
}

@INPROCEEDINGS{Moreland:SortLast,
  author={Moreland, K. and Wylie, B. and Pavlakos, C.},
  booktitle={Proceedings of the IEEE Symposium on Parallel and Large-Data Visualization and Graphics},
  title={Sort-last parallel rendering for viewing extremely large data sets on tile displays},
  year={2001},
  }

@INPROCEEDINGS{Peterka:2009b,
  author={Peterka, Tom and Yu, Hongfeng and Ross, Robert and Ma, Kwan-Liu and Latham, Rob},
  booktitle={Proceedings of the International Conference on Parallel Processing},
  title={{End}-to-{End} {Study} of {Parallel} {Volume} {Rendering} on the {IBM Blue Gene/P}},
  pages = {566-573},
  series = {ICPP~'09},
  year={2009},
  doi = {10.1109/ICPP.2009.27}
  }

@inproceedings{icet,
author = {Moreland, Kenneth and Kendall, Wesley and Peterka, Tom and Huang, Jian},
title = {{An} {Image} {Compositing} {Solution} at {Scale}},
year = {2011},
booktitle = {Proceedings of International Conference for High Performance Computing, Networking, Storage and Analysis},
articleno = {25},
series = {SC~'11}
}

@inproceedings {Navratil12,
booktitle = {Eurographics Symposium on Parallel Graphics and Visualization},
editor = {Hank Childs and Torsten Kuhlen and Fabio Marton},
title = {{Dynamic} {Scheduling} for {Large}-{Scale} {Distributed}-{Memory} {Ray} {Tracing}},
author = {Navrátil, Paul A. and Fussell, Donald S. and Lin, Calvin and Childs, Hank},
year = {2012},
}

@article{Jaros:2021,
    author = {Jaro\v{s}, Milan and \v{R}\'{\i}ha, Lubom\'{\i}r and Strako\v{s}, Petr and \v{S}pe\v{t}ko, Mat\v{e}j}, 
    title = {{GPU} Accelerated Path Tracing of Massive Scenes}, 
    year = {2021},
    volume = {40}, 
    number = {2}, 
    journal = {ACM Transactions on Graphics}, 
    articleno = {16}, 
    note = {{Article no. 16, 17 pages}},
    doi = {10.1145/344780}
}

@inproceedings{zellmann,
title={Finding efficient spatial distributions for massively instanced {3-D} models},
author={Zellmann, Stefan and Morrical, Nathan and Wald, Ingo and Pascucci, Valerio},
booktitle={Proceedings of the Eurographics Symposium on Parallel Graphics and Visualization},
series = {EGPGV~'20},
doi = {10.2312/pgv.20201070},
year=2020,
}

@article{usher_scalable_2019,
journal = {Computer Graphics Forum},
title = {{Scalable Ray Tracing Using the Distributed FrameBuffer}},
author = {Usher, Will and Wald, Ingo and Amstutz, Jefferson and Günther, Johannes and Brownlee, Carson and Pascucci, Valerio},
year = {2019},
volume=38,
issue=3,
publisher = {The Eurographics Association and John Wiley & Sons Ltd.},
ISSN = {1467-8659},
DOI = {10.1111/cgf.13702}
}

@misc{moana,
author = {Tamstorf, Rasmus and Pritchett, Heather},
title = {Moana Island Scene},
howpublished = {\url{http://datasets.disneyanimation.com/moanaislandscene/island-README-v1.1.pdf}},
year=2018,
}

@misc{davinci,
author = {{NVIDIA Corp.}},
title = {{da Vinci's Workshop — Omniverse USD}},
howpublished = {\url{https://docs.omniverse.nvidia.com/usd/latest/usd_content_samples/davinci_workshop.html}},
year=2024,
}

\end{document}